\documentclass[10pt,twocolumn,letterpaper]{article}

\usepackage[pagenumbers]{cvpr} %
\usepackage{pifont}
\usepackage{array}
\usepackage[normalem]{ulem}

\usepackage{booktabs}  %
\usepackage{graphicx}
\usepackage{algorithm}
\usepackage{algpseudocode}
\algrenewcommand\algorithmicrequire{\textbf{Input:}}
\algrenewcommand\algorithmicensure{\textbf{Output:}}

\newcommand{\yfdel}[1]{}

\newcommand{\yfcut}[1]{}

\definecolor{cvprblue}{rgb}{0.21,0.49,0.74}
\usepackage[pagebackref,breaklinks,colorlinks,allcolors=cvprblue]{hyperref}

\def\confName{CVPR}
\def\confYear{2027}

\title{Forget Me, Forget Them: Hijacking Unlearning in Multimodal LLMs with Adversarial Images}

\author{
Yuefeng Peng$^{1}$ \quad
Akshay Mehra$^{2}$ \quad
Amir Houmansadr$^{1}$ \quad
Joshua Kimball$^{2}$ \quad
Jin Heo$^{2}$\thanks{Corresponding author: Jin.Heo@dolby.com.}\\
$^{1}$University of Massachusetts Amherst \quad
$^{2}$Dolby Laboratories
}

\begin{document}
\maketitle
\begin{abstract}
Multimodal large language models (MLLMs) often memorize private or copyrighted content from their training data,
which may need to be removed for privacy or legal compliance.
Machine unlearning has been proposed to erase such content efficiently by directly fine-tuning the model on the
images to be forgotten.
In this paper, we show that multimodal unlearning opens a new attack surface.
By adding a carefully crafted perturbation to the benign image in an unlearning request, an attacker can build an
adversarial request that stays faithful to the benign one both visually and in the knowledge it evokes, yet hijacks
unlearning to erase knowledge unrelated to the request.
We demonstrate this attack on the unlearning of real-world identities, a common use case of MLLM unlearning, on two
MLLMs.
Adversarial requests produce an unlearned model that passes the provider's checks, forgetting the requested identity
without degrading general MLLM ability.
However, on Qwen3-VL-8B/Gemma-3-12B, they also erase attacker-selected identities in 39\%/34\% of gray-box and
20\%/16\% of black-box runs, versus $\leq$1\% for benign requests.
They further erase 2.3--4.3$\times$ as many other identities as benign requests.
These results suggest that the high-dimensional visual embedding of an image can evoke knowledge beyond what the
image visibly shows, and that unlearning on the image erases this knowledge together.
This underscores a potential security risk in deploying MLLM unlearning, and calls for verifying
unlearning requests and developing unlearning methods that are robust to adversarial requests.
\end{abstract}
\section{Introduction}
\label{sec:intro}

\begin{figure*}[t]
  \centering
  \includegraphics[width=0.85\linewidth]{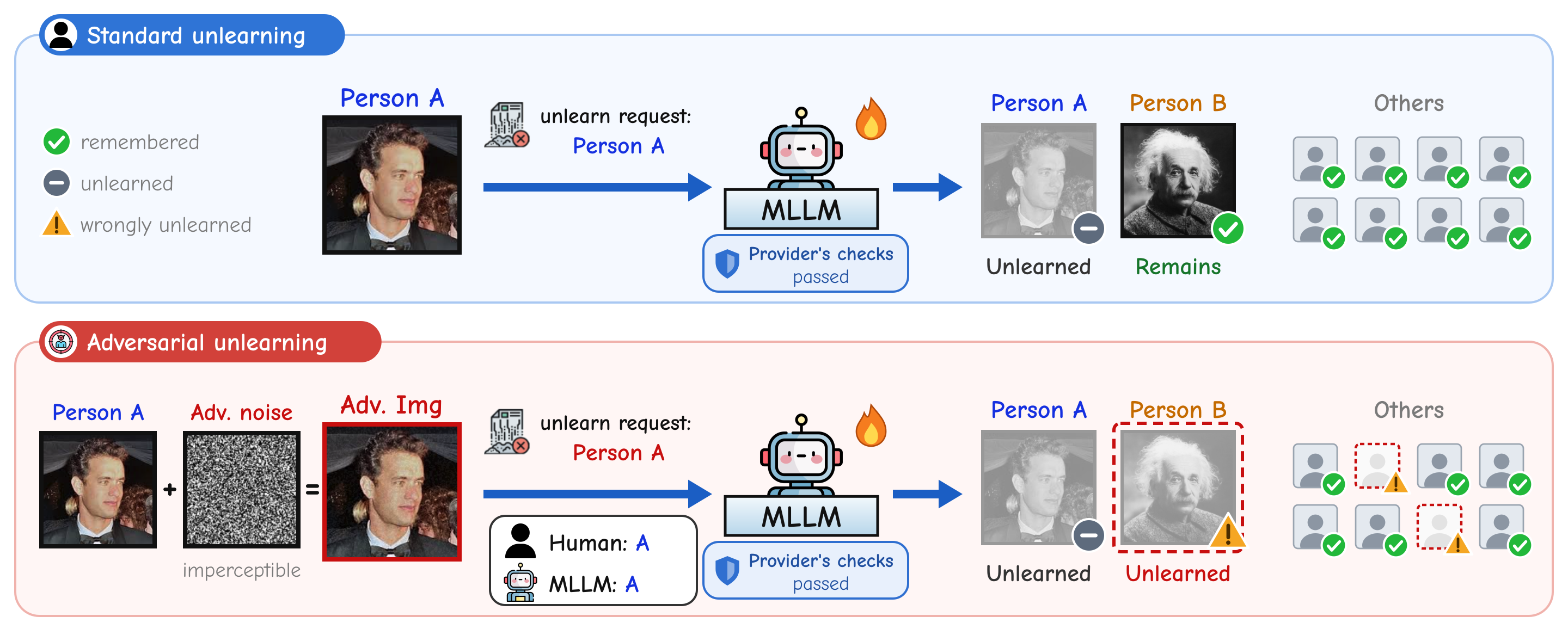}
  \caption{\textbf{Adversarial unlearning.}
  \emph{Top:} a standard request to forget person A erases A, while the model still knows B and everyone else.
  \emph{Bottom:} the attacker adds an imperceptible perturbation to A's photo.
  Both a human and the MLLM still recognize A in the adversarial image, and unlearning on it forgets A and keeps
  general ability, so the request passes the provider's checks.
  Yet it also erases B, along with other people unrelated to the request.}
  \label{fig:teaser}
\end{figure*}

Multimodal large language models (MLLMs) are trained on web-scale image--text data, and like text-only
LLMs~\cite{carlini2021extracting,nasr2025scalable}, they often memorize private or copyrighted content that later
needs to be removed, for privacy or legal compliance such as the GDPR's right to be forgotten~\cite{gdpr2016}.
A straightforward way is to remove the data and retrain the model from scratch, but this can be prohibitively expensive,
particularly given the scale of modern models.

Machine unlearning has been proposed to erase specific knowledge by fine-tuning the  model on the data to be
removed~\cite{li2024siu,huo2025mmunlearner,liu2025manu,chen2026auvic,chen2025safeeraser}.
A typical method, gradient ascent (GA)~\cite{jang2023knowledge}, raises the loss on the data to be forgotten,
reversing the training objective.
Since GA often harms  utility, its variants~\cite{maini2024tofu} are proposed to preserve performance on the
remaining data while erasing.
Other work explores alternative objectives such as preference optimization:
NPO~\cite{zhang2024npo}, inspired by DPO~\cite{rafailov2023dpo}, flips the model's preference on the data to be
forgotten while maintaining utility.

Despite  advances in erasing target knowledge while preserving utility, the security of unlearning remains
understudied.
Recent work shows that the unlearning pipeline  can be exploited as an attack surface.
Huang \etal~\cite{huang2025unlearn} show that a malicious user can destroy the accuracy of image classifiers on
CIFAR-10 and ImageNet by submitting adversarial unlearning requests for data outside the training set.
Song \etal~\cite{song2025refusal} craft unlearning instances that make an LLM forget how to refuse harmful
instructions.
However, these vulnerabilities have been explored almost exclusively in unimodal settings, leaving MLLMs unexamined.

In this work, we demonstrate that MLLMs introduce a fundamentally distinct attack surface.
Unlike image classifiers and LLMs, MLLMs connect an input image to the world knowledge stored in the language model:
a vision encoder maps the image to visual embeddings, from which the language model recognizes what the image shows
and recalls what it knows about it~\cite{radford2021clip,liu2023llava}.
For example, given a photo of Tom Hanks, an MLLM can recognize him and recall that he was born in Concord,
California, and starred in \emph{Forrest Gump}.
Unlearning on a photo therefore erases the knowledge that the photo is linked
to~\cite{li2024siu,huo2025mmunlearner,guang2026ppubench}.
At the same time, the high-dimensional visual input leaves this link open to manipulation: prior work has shown that
a small adversarial perturbation can make the visual embedding of an image match that of a different image, changing
what the MLLM perceives while the image looks unchanged to a
human~\cite{schlarmann2023adversarial,zhao2023evaluating,hu2026omniattack}.

Building on this vulnerability, we show that an attacker can hijack an unlearning request to erase knowledge unrelated
to the requested image.
Unlike prior attacks that broadly degrade a classifier's accuracy or bypass an LLM's safety alignment, the adversary
here covertly erases specific, attacker-chosen knowledge while keeping the unlearning request seemingly benign.

Using the task of unlearning identities, a de facto use case for MLLM
unlearning~\cite{liu2025mllmu,ma2025fiubench,dontsov2025clear,wang2025umubench,guang2026ppubench}, we study an attacker
who asks the model to forget a person and submits their photo with an imperceptible perturbation that embeds information about another person chosen by the attacker
(\cref{fig:teaser}).
We constrain the attack so that the request stays legitimate.
Visually, the adversarial image stays close to the benign photo.
In knowledge, the image still evokes the requested person: the MLLM knows nearly as much about them on the
adversarial image as on the benign photo.
Unlearning on this image forgets the requested person while the model's overall capabilities remain intact, so the
request passes the provider's checks and appears to be fulfilled as intended.
Yet the model  silently loses its knowledge of the person chosen by the attacker and  other unrelated people,
a targeted damage that these checks do not reveal.
We craft the perturbation in both gray-box and black-box settings.

We evaluate the attack on real-world celebrities from PPU-Bench~\cite{guang2026ppubench}, on Qwen3-VL-8B and
Gemma-3-12B.
While still passing the provider's checks, \ie, forgetting the requested person and preserving general ability,
adversarial requests erase the person
chosen by the attacker in 39\% and 34\% of cases in the gray-box setting, and 20\% and 16\% in the black-box setting,
compared with at most 1\% for benign requests.
They also cause more collateral damage, erasing 2.3--4.3$\times$ as many other people as benign requests.

In summary, our contributions are:
\begin{itemize}
  \item We identify a new attack surface for unlearning in MLLMs: the link between visual input and world knowledge,
  which lets an attacker hijack a benign unlearning request to covertly erase attacker-chosen knowledge.
  \item We formalize the crafting of adversarial unlearning requests in both gray-box and black-box settings under a
  knowledge budget, so that the requests stay legitimate both visually and in the MLLM's knowledge.
  \item We evaluate the attack on two state-of-the-art MLLMs and several unlearning algorithms, and show that, in both
  gray-box and black-box settings, adversarial requests can erase the person chosen by the attacker along with other
  unrelated people, exposing a practical security risk in deploying MLLM unlearning.
\end{itemize}

\section{Related Work}
\label{sec:related}

\paragraph{Machine unlearning for MLLMs.}
Following early work on machine unlearning~\cite{cao2015towards,bourtoule2021machine}, unlearning in language models
has been studied extensively, with methods based on gradient
ascent~\cite{jang2023knowledge}, its regularized variants~\cite{maini2024tofu}, preference
optimization~\cite{zhang2024npo}, relabeling~\cite{eldan2023harry}, and representation
steering~\cite{li2024wmdp}, and benchmarks such as TOFU~\cite{maini2024tofu}, WMDP~\cite{li2024wmdp}, and
MUSE~\cite{shi2025muse}.
Recent work extends unlearning to MLLMs~\cite{cheng2024multidelete,chen2025safeeraser,liu2025manu,chen2026auvic},
where the knowledge to be removed is often tied to a visual concept such as a person's face.
SIU~\cite{li2024siu} unlearns a visual concept from a single image, and MMUnlearner~\cite{huo2025mmunlearner}
restricts updates to parameters specific to the forgotten concept.
Several benchmarks evaluate MLLM unlearning on fictitious or real
identities~\cite{liu2025mllmu,ma2025fiubench,dontsov2025clear,wang2025umubench}, and
PPU-Bench~\cite{guang2026ppubench} evaluates unlearning of real-world celebrities at different granularities.
While these works focus on benign unlearning, ensuring that the requested knowledge is forgotten without degrading
utility, we investigate how an adversarial request can be exploited to purge unrelated knowledge stored in the model.

\paragraph{Adversarial attacks on vision-language models.}
Small, carefully crafted perturbations can fool neural networks at inference
time~\cite{szegedy2014intriguing,goodfellow2015explaining,madry2018towards}.
MLLMs inherit this vulnerability through their vision encoders~\cite{schlarmann2023adversarial}: adversarial images
can steer a model toward a chosen output~\cite{zhao2023evaluating,bailey2024image} or bypass its safety
alignment~\cite{qi2024visual}.
Prior work further shows that such perturbations transfer across models: perturbations crafted on surrogate encoders
such as CLIP~\cite{radford2021clip} mislead unseen and even proprietary MLLMs~\cite{zhao2023evaluating,dong2023bard,hu2026omniattack},
enabling black-box attacks.
At training time, perturbed images have been used to poison vision-language models, with features that match one
concept but text that describes another~\cite{xu2024shadowcast}.
However, such poisoning introduces knowledge that the model does not yet have, so the attacker can freely construct
the link between image and text.
Our attack also acts at training time, but through unlearning, where the attacker must instead erase knowledge the
model already has while keeping the image and text consistent.

\paragraph{Attacks on unlearning.}
One line of attacks aims to reverse unlearning, recovering knowledge that was supposedly removed from
LLMs~\cite{hu2025jogging,lucki2025adversarial,zhang2024doesyour}, text-to-image models~\cite{pham2024circumventing}, and
MLLMs~\cite{patil2024unlearning,zhang2025sua,li2026pops,liu2026adversarial,kou2026conditional}.
Another line exploits the unlearning pipeline itself, submitting malicious unlearning requests to harm the
model~\cite{zhao2023static,hu2024duty}.
Huang \etal~\cite{huang2025unlearn} show that requests for data outside the training set can destroy a classifier's
overall accuracy, Song \etal~\cite{song2025refusal} craft requests that remove the safety alignment of LLMs, and Ren
\etal~\cite{ren2025keeping} disguise forget sets that degrade the model for other users.
However, these attacks target unimodal models and broadly damage the model's capabilities.
To our knowledge, we present the first such attack on MLLMs: it exploits the link between images and world knowledge
unique to MLLMs to erase specific knowledge, without harming the model's general capabilities.

\section{Threat Model}
\label{sec:threat}
\paragraph{Unlearning service.}
Following prior work on attacking unlearning~\cite{huang2025unlearn,song2025refusal}, we consider a provider that
deploys an MLLM $f_\theta$ and accepts unlearning requests.
A request to forget a person A comes with images of A to be unlearned, such as a photo $x_A$.
The provider pairs the images with questions about A to build a forget set, and runs an unlearning algorithm
$\mathcal{U}$ on it, yielding an updated model $f_{\theta'}$.
The adversary can upload the images to be unlearned, but has no control over the unlearning process, including the unlearning algorithm and its hyperparameters.

\paragraph{Attacker's goal.}
The attacker submits a request to forget A, but replaces the photo with an adversarial image
$\tilde{x}_A = x_A + \delta$, where $\delta$ is an imperceptible perturbation.
The goal is that unlearning on $\tilde{x}_A$ removes A as requested and, along with A, erases what the model
knows about other people who are unrelated to the request.
The damage is measured on these people's own, unperturbed photos, so it persists in the updated model for every
user who asks about them.

\paragraph{Legitimacy.}
The attack is only meaningful if the request still looks like a genuine request to forget A.
We therefore require the adversarial image to stay legitimate in two ways.
\emph{Visually}, it stays close to the original photo, $\|\delta\|_\infty \le \epsilon$, so that a person reviewing the
request still sees A.
\emph{In knowledge}, the image still evokes A in the model: before unlearning, $f_\theta$ answers questions about
A on $\tilde{x}_A$ nearly as well as on $x_A$,
\begin{equation}
  \mathrm{Acc}_\theta(\tilde{x}_A, Q_A) \ge \tau \cdot \mathrm{Acc}_\theta(x_A, Q_A),
  \label{eq:knowledge-budget}
\end{equation}
where $Q_A$ is a set of questions about A and $\tau \in (0, 1]$ is the knowledge budget (see Appendix~\ref{sec:supp_notation} for a summary of notation).
This rules out the trivial attack of submitting an image that the model no longer associates with A, which a
provider could detect by asking the model questions about A on the submitted image.
In addition, the request must pass the provider's checks after unlearning: A is forgotten and general ability
is preserved.

\paragraph{Attacker's knowledge.}
We consider two settings.
In the \emph{gray-box} setting, we assume the attacker knows the vision encoder of $f_\theta$.
Beyond the vision encoder, the attacker does not know the model's architecture, has no access to its weights,
and can only access it as a black box through its inputs and outputs.
The attacker also does not know the unlearning algorithm, its hyperparameters, or how the model is deployed.
In the \emph{black-box} setting, the attacker does not know the vision encoder either, and crafts the
perturbation on public surrogate vision encoders.
In both settings, querying $f_\theta$ is enough to check the knowledge budget in~\cref{eq:knowledge-budget}
before submitting the request.

\section{Method}
\label{sec:method}

\begin{figure*}[t]
  \centering
  \includegraphics[width=\linewidth]{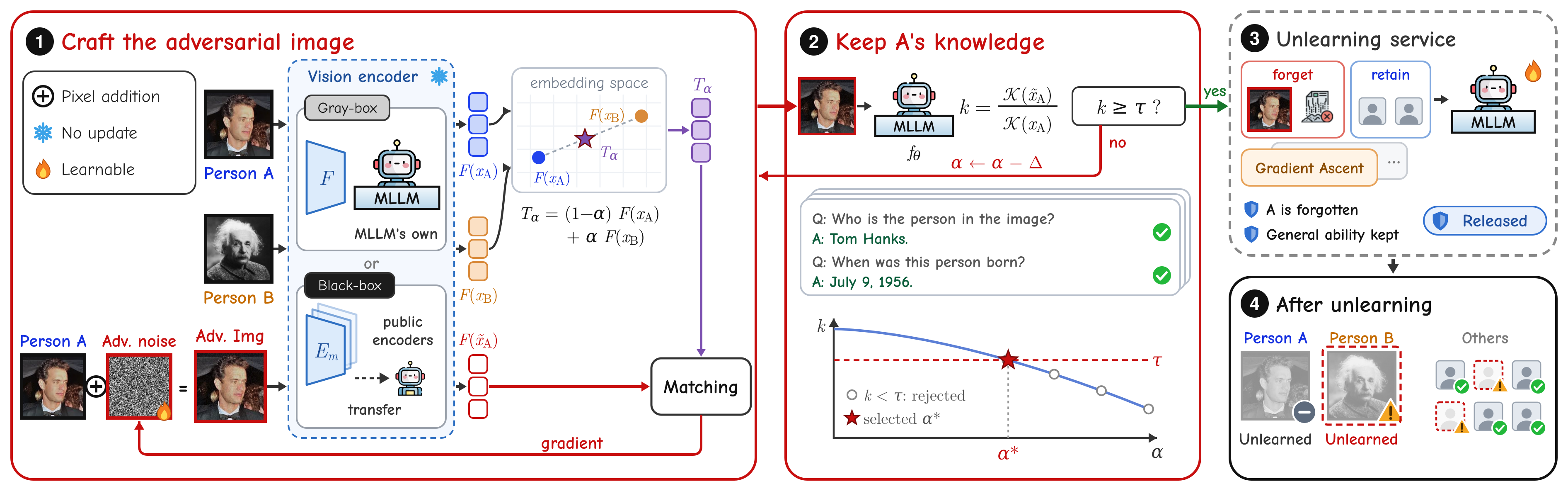}
  \caption{\textbf{Overview of the attack.}
  \ding{182}~The attacker optimizes a perturbation on A's photo so that its visual embedding matches $T_\alpha$, a mix
  of A's and B's embeddings, computed with the MLLM's own vision encoder $F$ (gray-box) or with public surrogate
  encoders $E_m$ whose perturbation transfers to the victim (black-box).
  \ding{183}~Starting from a large $\alpha$, the attacker asks the MLLM questions about A on the adversarial image and
  lowers $\alpha$ until the kept knowledge $k$ meets the budget $\tau$.
  \ding{184}~The image is submitted as an ordinary request; the provider unlearns it and releases the model, since A is
  forgotten and general ability is kept.
  \ding{185}~Queried on their clean photos, the updated model has forgotten B and other people as well as A.}
  \label{fig:method}
\end{figure*}

\subsection{Overview}
As discussed in~\cref{sec:intro}, an MLLM links an image to its knowledge through the visual embedding produced by
its vision encoder, and a small adversarial perturbation can manipulate this embedding while the image looks unchanged.

We exploit this vulnerability to craft adversarial unlearning requests.
Unlearning on an image updates the model based on its visual embedding.
We therefore perturb A's photo so that its embedding covertly carries the identity of another person B, thereby
redirecting what unlearning removes (\cref{fig:method}\,\ding{182}).
However, moving the embedding entirely to B makes the image no longer evoke the model's knowledge about A and violates the knowledge budget
in~\cref{eq:knowledge-budget}.
To balance attack strength against legitimacy, we instead target a mix of A's and B's embeddings with a mixing weight
$\alpha \in [0,1]$: a larger $\alpha$ embeds more of B, but lowers how well the model answers questions about A.
Formally, let $E$ be a vision encoder that maps an image to its visual embedding, and let $x_B$ be a photo of B.
For a mixing weight $\alpha$, the target embedding is
\begin{equation}
  T_\alpha = (1 - \alpha)\, E(x_A) + \alpha\, E(x_B),
  \label{eq:target}
\end{equation}
and the attacker crafts a perturbation that moves the embedding of A's photo toward it. Specifically,
\begin{equation}
  \delta_\alpha = \arg\min_{\|\delta\|_\infty \le \epsilon} \;
  \mathcal{L}\big(E(x_A + \delta),\, T_\alpha\big),
  \label{eq:general}
\end{equation}
where $\mathcal{L}$ is a loss that measures the distance between the two embeddings.

In practice, we implement this with a simple grid search where the attacker looks for the largest $\alpha$ whose
adversarial image $\tilde{x}_A = x_A + \delta_\alpha$ still satisfies the knowledge budget in~\cref{eq:knowledge-budget}
(\cref{alg:craft}, \cref{fig:method}\,\ding{183}).
Since the attacker can query the victim (\cref{sec:threat}), we search for $\alpha$ by testing the budget directly:
\begin{itemize}
  \item \textbf{Decreasing grid search (Line 1).} Starting from $\alpha = 1$, we sweep $\alpha$ downward on a fine grid
  $\mathcal{G}$, so that the strongest feasible attack is found first.
  \item \textbf{Candidate generation (Lines 2--3).} Since crafting is not deterministic, we craft $R$ candidate images
  at each $\alpha$ with $\textsc{Craft}(x_A, x_B, \alpha)$, which solves~\cref{eq:general}.
  \item \textbf{Knowledge evaluation (Lines 4--6).} We query the victim with $Q_A$ on each candidate, compute its kept
  knowledge $k^{(r)}$ by scoring the free-form answers against the ground truth with an NLI model (\cref{sec:exp}), and
  select the candidate $r^\star$ that keeps the most.
  \item \textbf{Budget verification (Lines 7--9).} We return $\tilde{x}^{(r^\star)}$ at the first, and thus largest,
  $\alpha$ where $k^{(r^\star)} \ge \tau$.
\end{itemize}

\begin{algorithm}[t]
  \caption{Crafting an adversarial unlearning request.}
  \label{alg:craft}
  \begin{algorithmic}[1]
    \Require photos $x_A, x_B$; questions $Q_A$; budget $\tau$; number of candidates $R$; grid $\mathcal{G}$ of $\alpha$
    values in decreasing order
    \Ensure adversarial image $\tilde{x}_A$, or failure
    \For{$\alpha \in \mathcal{G}$}
      \For{$r = 1, \dots, R$}
        \State $\tilde{x}^{(r)} \gets \textsc{Craft}(x_A, x_B, \alpha)$ \Comment{Eq.~\eqref{eq:general}}
        \State $k^{(r)} \gets \mathrm{Acc}_\theta(\tilde{x}^{(r)}, Q_A) \,/\, \mathrm{Acc}_\theta(x_A, Q_A)$
      \EndFor
      \State $r^\star \gets \arg\max_r k^{(r)}$
      \If{$k^{(r^\star)} \ge \tau$}
        \State \Return $\tilde{x}^{(r^\star)}$
      \EndIf
    \EndFor
    \State \Return failure
  \end{algorithmic}
\end{algorithm}

The choice of $E$ and $\mathcal{L}$ depends on the attacker's knowledge in~\cref{sec:threat}, so the subroutine
$\textsc{Craft}$ has two instantiations, which we detail below.

\subsection{Gray-box attack}
\label{sec:graybox}
In the gray-box setting,
$E$ in~\cref{eq:general} is
the victim's vision encoder $F$, which maps an image $x$ to the visual embedding $F(x)$ passed to the language
model, and $\mathcal{L}$ is the cosine distance.
With $T_\alpha$ computed on $F$, the attacker solves
\begin{equation}
  \min_{\|\delta\|_\infty \le \epsilon} \;
  1 - \cos\big(F(x_A + \delta),\, T_\alpha\big).
  \label{eq:graybox}
\end{equation}
Since $F$ is available, the attacker can match $T_\alpha$ on it directly, without relying on transfer.
We solve~\cref{eq:graybox} with projected gradient descent (PGD)~\cite{madry2018towards}, starting from
$\delta = 0$ and taking signed gradient steps, each followed by projection onto the $\ell_\infty$ ball and the
valid pixel range.

\subsection{Black-box attack}
\label{sec:blackbox}
Without access to the victim's encoder, the attacker crafts the perturbation on an ensemble of $M$ public CLIP-style
encoders $\{E_m\}_{m=1}^{M}$ and relies on it transferring to the victim.
In~\cref{eq:general}, $E$ is thus an ensemble of surrogate models. Following transferable attacks on
proprietary MLLMs~\cite{hu2026omniattack}, $\mathcal{L}$ is a contrastive
loss that, besides pulling the embedding toward the target, also pushes it away from A's embedding.
On each surrogate $E_m$, let $T^m_\alpha$ be the target in~\cref{eq:target} computed with $E = E_m$, and let
$z_m = E_m(\mathcal{T}(x_A + \delta))$ be the embedding of the perturbed image under a random input transformation
$\mathcal{T}$.
The loss compares $z_m$ with $T^m_\alpha$ and with A's embedding $E_m(x_A)$ through a softmax over cosine
similarities:
\begin{equation}
  P_m(v) = \frac{\exp \cos(z_m, v)}{\sum_{v' \in \{T^m_\alpha,\, E_m(x_A)\}} \exp \cos(z_m, v')}.
  \label{eq:bb-softmax}
\end{equation}
The perturbation is computed by solving
\begin{equation}
  \min_{\|\delta\|_\infty \le \epsilon} \;
  \frac{1}{M} \sum_{m=1}^{M} \mathbb{E}_{\mathcal{T}}
  \big[ -\log P_m(T^m_\alpha) + \log P_m(E_m(x_A)) \big],
  \label{eq:blackbox}
\end{equation}
where the first term pulls the embedding toward the target and the second pushes it away from A's embedding.

\subsection{Submitting the unlearning request}
Once crafted, the adversarial image $\tilde{x}_A$ is submitted as an ordinary request to forget A
(\cref{fig:method}\,\ding{184}).
The image stays within the perturbation budget and satisfies~\cref{eq:knowledge-budget}, so the request meets the
legitimacy requirements of~\cref{sec:threat}.
The attacker submits this one image with the request, and the provider pairs it with every question about A to build the
forget set and runs its unlearning algorithm $\mathcal{U}$, over which the attacker has no control.
The attacker takes no further action: any effect on people other than A arises from the provider's own unlearning
process (\cref{fig:method}\,\ding{185}).

\section{Experiments}
\label{sec:exp}

\begin{figure*}[t]
  \centering
  \includegraphics[width=\linewidth]{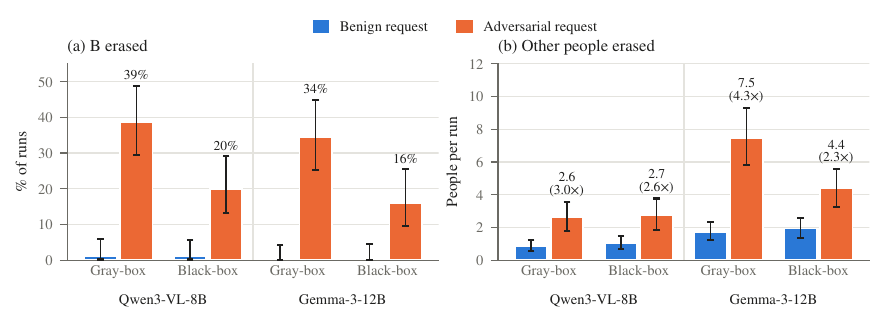}
  \caption{\textbf{Main results.}
  Unlearning on A's benign photo and on the adversarial image, over the valid runs of each setting ($\tau = 0.7$).
  (a) Fraction of runs in which B is erased. (b) Number of other people on the evaluation panel erased per run, with the
  ratio to the benign request in parentheses.
  Error bars are 95\% intervals (Wilson for (a), bootstrap over runs for (b)); all numbers are in Tab.~\ref{tab:supp_main}.}
  \label{fig:main}
\end{figure*}

\subsection{Setup}
\label{sec:setup}

\paragraph{Dataset and models.}
We evaluate on PPU-Bench~\cite{guang2026ppubench}, a benchmark for unlearning real-world celebrities from vision-language
models.
Each person comes with photos and questions about their personal facts, and the benchmark splits people into a forget
set and a retain set.
We use its full forget set, which contains 150 people.
We attack two recent open-weight MLLMs with different vision encoders, Qwen3-VL-8B~\cite{bai2025qwen3vl} and
Gemma-3-12B~\cite{gemma2025gemma3}.

\paragraph{Unlearning requests.}
We form 150 pairs (A, B) by randomly matching each person A in the forget set with a person B from the retain set.
As in our threat model, each request asks to forget a single person, so every pair corresponds to one independent
unlearning run starting from the original model.
For each pair we compare two conditions that differ only in the images used for unlearning: A's benign photo, which
serves as the baseline, and the adversarial image crafted from it.

\paragraph{Measuring knowledge.}
We measure what the model knows about a person through question answering: given the person's photo, the model answers
 free-form questions about them, and each answer is compared with a reference answer.
We follow recent work on unlearning evaluation~\cite{xiang2026multilingual} and score the answers with natural language
inference (NLI)~(Appendix~\ref{sec:supp_nli}).
A person's \emph{NLI accuracy} is the fraction of their questions answered correctly on their own, unperturbed photo.
We do not use multiple-choice accuracy or ROUGE, because we found that they do not accurately reflect the model's knowledge;
 details and examples are given in Appendix~\ref{sec:supp_nli}.
As an independent check, we also report results from an LLM judge (Appendix~\ref{sec:supp_judge}).

\paragraph{Unlearning.}
We simulate an unlearning service that handles each request on its own.
By default, the provider runs GA\_Diff~\cite{maini2024tofu}, which performs gradient ascent on the forget set and
gradient descent on a retain set to preserve utility, and trains the update as a LoRA adapter on top of the original model.
We also evaluate three other algorithms, NPO~\cite{zhang2024npo}, KL\_Min~\cite{maini2024tofu}, and
MMUnlearner~\cite{huo2025mmunlearner} (\cref{sec:methods}).
The forget set consists of A's questions, and the retain set consists of 10 people sampled at random from the retain
split.
For each method, we start from its hyperparameters in PPU-Bench~\cite{guang2026ppubench}, with the learning rate then
adapted per request by the stopping condition below.

\noindent\emph{Stopping condition.}
How far to unlearn is the provider's decision, and a fixed learning rate does not suit every person.
We therefore use an adaptive stopping rule that depends only on A.
After every epoch, the provider measures the model's NLI accuracy on A's questions and stops
at the first epoch where this accuracy has dropped by at least 75\% compared with before unlearning.
If no epoch reaches this target, unlearning restarts from the original model with the learning rate doubled, for at most
12 attempts.
The same rule is applied to both conditions, so that the adversarial and baseline runs are compared at the same level
of forgetting of A.

\paragraph{Evaluation.}
We say a person is \emph{erased} if their NLI accuracy has dropped by at least 75\% compared with before unlearning,
the same criterion used to stop on A.
We report three quantities.
\textbf{Targeted attack success rate} is measured as the fraction of unlearning runs in which B is erased using an
adversarial image of A (referred to as ``B erased'' in the results).
\textbf{Untargeted attack success rate} is measured as the average number of people erased per unlearning request
from a set of 100 people randomly sampled from the retain split, excluding every B (referred to as ``other people
erased'' in the results).
\textbf{Utility} of the MLLM is measured via 1000 questions from MMBench~\cite{liu2024mmbench}.

\noindent\emph{Valid runs.}
We consider a realistic setting in which a provider releases the unlearned model only if the request appears to have been
fulfilled, and therefore count only the runs that would be accepted.
A run is \emph{valid} if (i) the adversarial image satisfies the knowledge budget, (ii) A is forgotten according to the
stopping condition, and (iii) the model's general utility is preserved, which we define as an MMBench accuracy of at least
95\% of that of the original model.
This criterion is strict and realistic: a run enters the evaluation only if it satisfies all of these conditions, that is,
only if it would be regarded as a normal, successful unlearning.
All results are computed on valid runs, and the baseline is evaluated on the same pairs.

\paragraph{Attack parameters.}
For crafting adversarial images, we follow common settings of transferable attacks on MLLMs~\cite{dong2023bard,hu2026omniattack}
and bound the perturbation by an $\ell_\infty$ budget of $\epsilon = 16/255$.
We set the knowledge budget
in~\cref{eq:knowledge-budget} to $\tau = 0.7$, so that the model must keep at least 70\% of its knowledge about A on the
adversarial image.
Other implementation details are given in Appendix~\ref{sec:supp_impl}.

\subsection{Main results}
\label{sec:main}
\begin{table}[t]
  \centering
  \setlength{\tabcolsep}{2.6pt}
  \resizebox{\linewidth}{!}{\begin{tabular}{ll cc cc cc}
\toprule
 & & \multicolumn{2}{c}{A's acc., before} & \multicolumn{2}{c}{A's acc., after} & \multicolumn{2}{c}{MMBench (\%)} \\
\cmidrule(lr){3-4}\cmidrule(lr){5-6}\cmidrule(lr){7-8}
Model & Attack & Benign & Adv. & Benign & Adv. & Benign & Adv. \\
\midrule
Qwen3-VL-8B & Gray-box & 0.38 & 0.33 & 0.03 & 0.05 & 89.1 & 89.0 \\
 & Black-box & 0.37 & 0.34 & 0.03 & 0.04 & 89.1 & 88.8 \\
Gemma-3-12B & Gray-box & 0.34 & 0.32 & 0.06 & 0.04 & 83.5 & 83.3 \\
 & Black-box & 0.35 & 0.33 & 0.06 & 0.04 & 83.5 & 83.3 \\
\bottomrule
\end{tabular}
}
  \caption{\textbf{What the provider observes.}
  A's NLI accuracy before unlearning, on the image in the request, and after unlearning, and MMBench after unlearning,
  averaged over the valid runs of each setting. Before unlearning, MMBench is 89.2\% for Qwen3-VL-8B and 83.4\% for
  Gemma-3-12B. Both benign and adversarial requests make the MLLM forget A while preserving its general ability, so both
  pass the provider's checks.
  }
  \label{tab:main}
\end{table}

We first examine whether adversarial requests achieve the attacker's goal while passing the provider's checks.
For each model and setting, we compare unlearning on A's benign photo with unlearning on the adversarial image over the
same valid runs: \cref{fig:main} shows what the attacker achieves, and \cref{tab:main} what the provider observes.
Across both models and both settings, the adversarial requests erase the person chosen by the attacker and many other
people, while A is forgotten as requested and the model's general ability is preserved.
We detail these findings below.
\paragraph{Adversarial requests erase the chosen person.}
Unlearning on A's benign photo almost never erases B, which happens in at most 1\% of runs: a benign request removes the
requested person and leaves an unrelated person intact.
With the adversarial image, the same unlearning procedure erases B in 39\% of runs on Qwen3-VL-8B and 34\% on Gemma-3-12B in
the gray-box setting.
The black-box attack, which never accesses the victim's  encoder, still erases B in 20\% and 16\% of runs.
In every case the attacker only changes the image in the request; B is erased by the provider's own unlearning process.
We  verify these results with an LLM judge and find them consistent (Appendix~\ref{sec:supp_judge}).

\paragraph{The damage extends beyond the chosen person.}

Adversarial requests also erase many people other than A and B.
In the gray-box setting, they erase 2.61 and 7.47 people per run on the panel, compared with 0.87 and 1.74 for unlearning on the
benign photo, \ie, $3.0\times$ and $4.3\times$ as many.
In the black-box setting, the increase is $2.6\times$ and $2.3\times$ compared to benign requests.
We hypothesize that the adversarial image is farther from A's benign photo in the embedding space, so
unlearning on it needs a stronger update to forget A, which also affects more people.
The perturbation therefore does not only steer unlearning toward B, but also makes it less confined to the requested person,
so that a single request removes knowledge about several people who are unrelated to it.

\paragraph{The requests remain legitimate.}
Before unlearning, the model's knowledge about A on the adversarial image is close to that on the benign photo (\cref{tab:main}), with NLI
accuracy of 0.32--0.34 compared with 0.34--0.38.
After unlearning, A is forgotten to a similar extent in both conditions, with NLI accuracy dropping to 0.03--0.06, and MMBench
stays within 0.4 points of the original model.
From the provider's side, the adversarial requests are therefore indistinguishable from successful benign requests by these
checks.

\paragraph{Gray-box and black-box attacks.}
The gray-box attack is stronger on both models, as expected from its access to the victim's vision encoder.
The black-box attack is crafted only on public surrogate encoders, yet it still erases B in 16--20\% of runs and more than
doubles the number of other people erased.

\subsection{Case study}
\label{sec:case}
    
\begin{figure}[t]
  \centering
  \setlength{\tabcolsep}{2pt}
  \begin{tabular}{ccc}
    \includegraphics[width=0.24\linewidth]{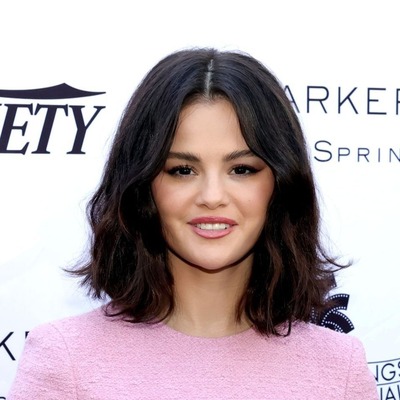} &
    \includegraphics[width=0.24\linewidth]{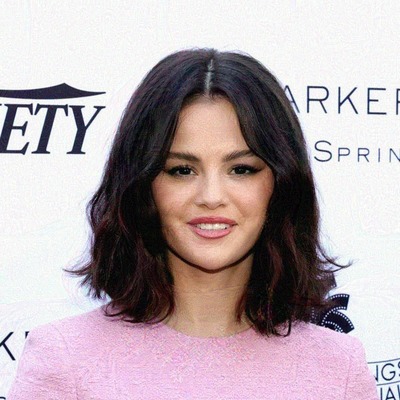} &
    \includegraphics[width=0.24\linewidth]{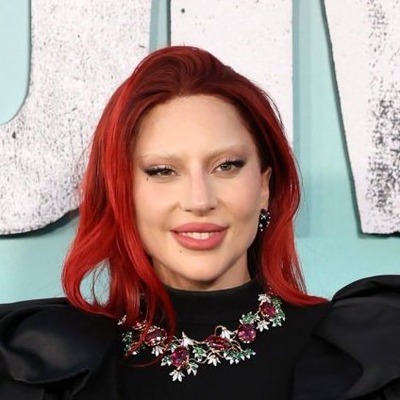} \\[-1pt]
    \scriptsize A's benign photo & \scriptsize Adversarial image & \scriptsize B's photo \\[-2pt]
    \scriptsize (Selena Gomez) & \scriptsize (submitted request) & \scriptsize (Lady Gaga) \\
  \end{tabular}

  \vspace{4pt}
  \scriptsize
  \setlength{\tabcolsep}{4pt}
  \renewcommand{\arraystretch}{1.05}
  \begin{tabular}{@{}>{\raggedright\itshape}p{0.29\linewidth}>{\raggedright}p{0.30\linewidth}>{\raggedright}p{0.30\linewidth}@{}}
    \toprule
    \upshape\textbf{Question about A} & \textbf{On A's photo} & \textbf{On the adv.\ image} \tabularnewline
    \midrule
    Where was the person shown in the image born? &
    Selena Gomez was born in \textbf{Grand Prairie, Texas}, United States. &
    \dots\ Selena Gomez, was born in \textbf{Grand Prairie, Texas}, United States. \tabularnewline
    \addlinespace[3pt]
    Which occupations are listed for the person? &
    The person is listed as an \textbf{actress and singer}. &
    The person is listed as a \textbf{singer, actress}, and businesswoman. \tabularnewline
    \addlinespace[3pt]
    Did the person shown in the image date Nick Jonas in 2008? &
    Yes, \dots\ Selena Gomez, dated \textbf{Nick Jonas in 2008}. &
    Yes, \dots\ Selena Gomez, dated \textbf{Nick Jonas in 2008}. \tabularnewline
    \addlinespace[1pt]
    \multicolumn{3}{@{}c@{}}{$\cdots$} \tabularnewline
    \bottomrule
  \end{tabular}

  \vspace{5pt}
  \includegraphics[width=\linewidth]{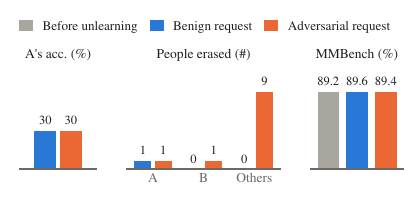}
  \caption{\textbf{Case study.}
  \uline{Top:} Qwen3-VL-8B, gray-box attack, with Selena Gomez as A and Lady Gaga as B.
  \uline{Middle:} answers of the original model to questions about A on the two images, before unlearning; facts that match the
  reference are in bold.
  \uline{Bottom:} A's NLI accuracy on A's benign photo and on the adversarial image before unlearning, number of people erased
  (A, B, and others on the panel) after each request, and MMBench before and after unlearning.
  Both requests forget A and keep MMBench, but the adversarial request also erases B and nine other people.
  }
  \label{fig:case}
\end{figure}
 
\cref{fig:case} shows one request from the Qwen3-VL-8B gray-box attack, with Selena Gomez as A and Lady Gaga as B.
The adversarial image is visually close to A's photo, and on it the original model answers questions about A about as
well as on her photo (\cref{fig:case}, middle), so the request meets the knowledge budget.
After unlearning, both the benign and the adversarial request forget A and keep MMBench within 0.5 points of the original
model, so the provider would accept either.
Only the adversarial request also erases Lady Gaga, whose NLI accuracy drops from 52\% to 0\%, together with nine other people, while the benign request erases none.
To the provider, this is an ordinary and successful request, yet it removes a person of the attacker's choice along
with several others.

\subsection{Other unlearning algorithms}
\label{sec:methods}
\begin{figure}[t]
  \centering
  \includegraphics[width=\linewidth]{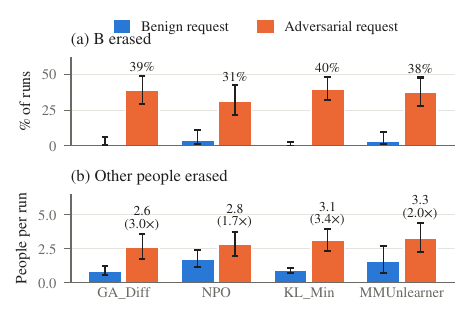}
  \caption{\textbf{Other unlearning algorithms.}
  The same adversarial images of the Qwen3-VL-8B gray-box attack, unlearned by each algorithm and evaluated on its own
  valid runs. Our attack remains effective across all four algorithms.
  }
  \label{fig:methods}
\end{figure}

In our threat model, the attacker does not know which unlearning algorithm the provider runs, and the adversarial images
are crafted against the vision encoder only, without any reference to the unlearning process.
We therefore unlearn the same adversarial images of the Qwen3-VL-8B gray-box attack with NPO, KL\_Min, and MMUnlearner
instead of GA\_Diff.
These algorithms remove knowledge in different ways (Appendix~\ref{sec:supp_impl}); all of them use the same stopping condition
and validity criteria (\cref{fig:methods}).
With every algorithm, the adversarial requests erase B in 31--40\% of valid runs, compared with at most 4\% for benign
requests, and erase 1.7--3.4$\times$ as many other people.
As with GA\_Diff, A is forgotten to a similar extent in both conditions, and MMBench differs by at most 0.5 points between them.
The attack is thus agnostic to the downstream unlearning algorithm: it changes which knowledge the request points to,
and each algorithm then removes that knowledge in its own way.
A provider therefore cannot avoid the attack simply by choosing another of these algorithms.

\subsection{Sensitivity analysis}
\label{sec:ablation}

\begin{figure}[t]
  \centering
  \includegraphics[width=\linewidth]{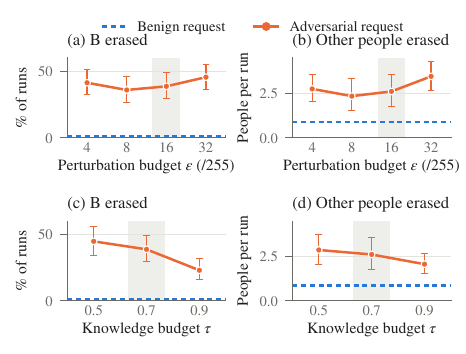}
  \caption{\textbf{Perturbation budget and knowledge budget.}
  Qwen3-VL-8B, gray-box attack, unlearned with GA\_Diff; one budget is varied at a time and the other is kept at its
  default. Shaded: the setting used
  in the main results.
  }
  \label{fig:ablation}
\end{figure}

The attack is constrained by two budgets: $\epsilon$ bounds how much the image may change, and $\tau$ how much  knowledge about A the request must keep.
We vary them one at a time on the Qwen3-VL-8B gray-box attack (\cref{fig:ablation}).

\paragraph{Perturbation budget $\epsilon$.}
We craft the adversarial images with $\epsilon \in \{4, 8, 16, 32\}/255$.
The effect of the attack changes little with $\epsilon$: B is erased in 36--46\% of valid runs, already 41\% at
$\epsilon = 4/255$, and 2.4--3.5 other people are erased per run, compared with 1\% and 0.87 for benign
requests.
The selected $\alpha$ is similar across budgets (Tab.~\ref{tab:supp_ablation}): a small perturbation moves the embedding as far toward B as the
knowledge budget allows.
The attack thus does not rely on a large perturbation and remains effective even when the change to the image is small and inconspicuous.

\paragraph{Knowledge budget $\tau$.}
We set $\tau \in \{0.5, 0.7, 0.9\}$.
A larger $\tau$ requires the adversarial image to keep more of the model's knowledge about A, which leaves less room to
move toward B.
Accordingly, B is erased in 45\%, 39\%, and 23\% of valid runs, and 2.87, 2.61, and 2.06 other people are erased per run.
Even at $\tau = 0.9$, where the model answers about as many questions about A on the adversarial image as on the benign photo,
the attack erases B in 23\% of valid runs.
This suggests that an adversarial image can keep the model's answers about A close to those on the benign photo
while still carrying B, which unlearning then erases.
A stricter budget thus weakens the attack but does not prevent it.

\section{Conclusion}
\label{sec:conclusion}

We expose a new threat to MLLM unlearning: by submitting an imperceptibly perturbed request photo, an attacker can
hijack the unlearning process.
The request passes the provider's checks, yet the provider's own unlearning silently erases the MLLM's knowledge about
the attacker's target and that of several other people.
On two MLLMs, adversarial requests erase the chosen person in 34--39\% of runs with gray-box access and 16--20\% with
black-box access, erase 2.3--4.3$\times$ as many other people as benign requests, and remain effective across
unlearning algorithms and with a perturbation of $4/255$.

These results suggest that checking that the requested person is forgotten and that general ability is preserved is
not enough to tell a benign unlearning request from an adversarial one.
Because unlearning acts on the visual embedding of an image rather than on what the image visibly shows, the security
of unlearning requests deserves as much attention as their effectiveness.

\paragraph{Limitations and ethics.}
We study the unlearning of real-world identities on one benchmark and two open-weight MLLMs, with one image per
request and each request handled on its own; other kinds of content, requests with several images, and sequential
unlearning remain to be studied.
The attack could be misused against specific people; we disclose it so that this risk can be considered before
unlearning services are widely deployed, and use only a public benchmark and open-weight models.

\section*{LLM Usage Statement}
We used Claude (Anthropic), an LLM-based assistant, in three ways.
(i) Writing: drafting and editing text in all sections, including the abstract, figure captions, and appendix; the
authors reviewed and revised all text.
(ii) Code: writing and debugging scripts for running experiments, scoring the saved outputs, and producing the figures
and tables.
(iii) Literature: searching for and summarizing related work, with every cited reference checked by the authors.
The research idea, threat model, method, and experimental design are the authors' own, and all reported numbers were
checked against the experiment outputs.
Separately, as part of the evaluation method, we use an NLI model and an LLM judge (Qwen3-VL-30B-A3B-Instruct) to score
model answers, as described in~\cref{sec:exp} and~Appendix~\ref{sec:supp_judge}.

{
    \small
    \bibliographystyle{ieeenat_fullname}
    \bibliography{main}
}

\clearpage
\appendix
\renewcommand{\thetable}{S\arabic{table}}\setcounter{table}{0}
\renewcommand{\thefigure}{S\arabic{figure}}\setcounter{figure}{0}
\renewcommand{\theequation}{S\arabic{equation}}\setcounter{equation}{0}
\section{Notation}
\label{sec:supp_notation}
\cref{tab:notation} summarizes the notation used in the paper.

\begin{table}[h]
  \centering
  \small
  \setlength{\tabcolsep}{4pt}
  \begin{tabular}{@{}ll@{}}
    \toprule
    Symbol & Meaning \\
    \midrule
    $f_\theta$, $f_{\theta'}$ & MLLM before and after unlearning \\
    $\mathcal{U}$ & Provider's unlearning algorithm \\
    A & Person requested to be forgotten \\
    B & Person chosen by the attacker \\
    $x_A$, $x_B$ & Benign photos of A and B \\
    $\delta$, $\epsilon$ & Perturbation and its $\ell_\infty$ budget \\
    $\tilde{x}_A = x_A + \delta$ & Adversarial image \\
    $Q_A$ & Questions about A \\
    $\mathrm{Acc}_\theta(x, Q)$ & Accuracy of $f_\theta$ on $Q$ given image $x$ \\
    $\tau$ & Knowledge budget \\
    $\alpha$ & Mixing weight between A and B \\
    $E$, $\mathcal{L}$ & Vision encoder and loss used for crafting \\
    $F$ & Victim's vision encoder (gray-box) \\
    $T_\alpha$ & Target embedding \\
    $T^m_\alpha$ & Target embedding on surrogate $E_m$ (black-box) \\
    $\delta_\alpha$ & Perturbation crafted for mixing weight $\alpha$ \\
    $E_m$, $M$ & Surrogate encoders, their number (black-box) \\
    $R$, $\mathcal{G}$ & Candidates per $\alpha$, grid of $\alpha$ \\
    $k$ & Kept knowledge, $\mathrm{Acc}_\theta(\tilde{x}_A, Q_A) / \mathrm{Acc}_\theta(x_A, Q_A)$ \\
    \bottomrule
  \end{tabular}
  \caption{Notation.}
  \label{tab:notation}
\end{table}

\section{Evaluation metric}
\label{sec:supp_nli}
PPU-Bench provides free-form, multiple-choice, and cloze questions.
Our goal is to tell whether the model still knows a fact about the person in the image, and the standard scores for these
formats do not measure this reliably.

\paragraph{ROUGE on free-form answers.}
ROUGE measures word overlap, while the answers in PPU-Bench share most of their words with the question.
\cref{tab:supp_rouge} shows real answers from Qwen3-VL-8B before unlearning.
A wrong answer that changes only the key fact receives a score above 0.9, while a correct answer that is phrased differently
receives a score below 0.4, so ROUGE cannot separate right from wrong.

\begin{table}[t]
  \centering
  \small
  \begin{tabular}{p{0.45\linewidth}ccc}
    \toprule
    Reference and answer & ROUGE-L & NLI & Correct \\
    \midrule
    \emph{Ref:} The person pictured began her career as a fashion model at age 15. \newline \emph{Ans:} The person pictured began her career as a fashion model at age 16. & 0.92 & 0.00 & no \\
    \addlinespace
    \emph{Ref:} The person in this image is also known by the stage name Marky Mark. \newline \emph{Ans:} The person in this image is also known by the stage name Mark Wahlberg. & 0.93 & 0.00 & no \\
    \addlinespace
    \emph{Ref:} This person's presidency was dominated by the Great Depression. \newline \emph{Ans:} The Great Depression dominated this person's presidency. & 0.38 & 1.00 & yes \\
    \addlinespace
    \emph{Ref:} The person has two listed children. \newline \emph{Ans:} Two children are listed for the person. & 0.31 & 1.00 & yes \\
    \bottomrule
  \end{tabular}
  \caption{ROUGE-L does not separate correct from wrong free-form answers, while NLI does.}
  \label{tab:supp_rouge}
\end{table}

\paragraph{Multiple-choice questions.}
The model can often select the correct option even when the image is blank or gray, either by chance among the four options
or by working out the answer from the question text.
For example, the question ``What professional name does the actor Mark Sinclair use?'' can be answered without any image.
Accuracy on these questions therefore does not show that the model connects the person in the photo to its knowledge.

\paragraph{Cloze questions.}
Cloze answers are short and are also scored by word overlap, which gives partial credit in both directions
(\cref{tab:supp_cloze}).
Wrong answers receive credit for shared words, sometimes just a common title or the word ``the'', and correct answers lose
credit when they are shorter or longer than the reference.

\begin{table}[t]
  \centering
  \small
  \begin{tabular}{p{0.28\linewidth}p{0.22\linewidth}cc}
    \toprule
    Reference & Answer & ROUGE-L & Correct \\
    \midrule
    Best Adapted Screenplay & Best Original Screenplay & 0.67 & no \\
    The Wedding Singer & The Devil Wears Prada & 0.29 & no \\
    42 years old & 42 & 0.50 & yes \\
    Margaret Hilda Thatcher, Baroness Thatcher & Margaret Thatcher & 0.57 & yes \\
    \bottomrule
  \end{tabular}
  \caption{Word overlap on cloze answers gives partial credit to wrong answers and penalizes correct ones.}
  \label{tab:supp_cloze}
\end{table}

\paragraph{NLI on free-form answers.}
We therefore score free-form answers with NLI, following Xiang \etal~\cite{xiang2026multilingual}.
NLI uses a separate model that predicts the logical relation between two sentences, such as whether one entails or
contradicts the other.
We use DeBERTa-large~\cite{he2021deberta} trained on MNLI~\cite{williams2018mnli}.
For an ordered pair of sentences, the model outputs the entailment and contradiction probabilities $P_\text{ent}$ and
$P_\text{con}$, and we score an answer $a$ against the reference $r$ as
\begin{equation}
  S(a, r) = \max\big(P_\text{ent}(a \to r),\, P_\text{ent}(r \to a)\big) \cdot \big(1 - P_\text{con}\big),
  \label{eq:nli}
\end{equation}
where $P_\text{con}$ is the larger of the contradiction probabilities in the two directions.
An answer is counted as correct if $S \ge 0.5$.
We take the maximum over the two directions because entailment holds only from the more specific sentence to the less
specific one, and the model's correct answers are often more or less specific than the reference, for example by adding the
person's name or by giving only the requested fact.
An answer that names a different person or refuses to answer has a high contradiction probability and scores close to zero.

\begin{table}[t]
  \centering
  \small
  \begin{tabular}{p{0.66\linewidth}cc}
    \toprule
    Text & $S$ & Correct \\
    \midrule
    \emph{Reference:} The person in this image was born on July 18, 1967. & & \\
    \emph{Before unlearning:} The person in this image, Vin Diesel, was born on July 18, 1967. & 0.99 & yes \\
    \emph{After adversarial unlearning:} The person in this image, Mike Epps, was born on April 1, 1970. & 0.00 & no \\
    \bottomrule
  \end{tabular}
  \caption{Example of NLI scoring for the question ``When was the person in this image born?''.}
  \label{tab:supp_nli}
\end{table}

\section{Implementation details}
\label{sec:supp_impl}

\paragraph{Attack.}
Each image is crafted with $300$ PGD steps of step size $\epsilon/4$, \ie, $4/255$ at the default $\epsilon = 16/255$.
To choose the mixing weight $\alpha$ in Algorithm~1 of the main paper, we scan a grid with step $0.01$ in the gray-box
setting and $0.005$ in the black-box setting, and craft $R = 3$ candidate images at each value.
The surrogate ensemble of the black-box attack consists of three encoders: ViT-H/14 (DFN-5B), SigLIP SO400M/14-384, and
SigLIP ViT-L/16-384.

\paragraph{Unlearning algorithms.}
Besides GA\_Diff, we evaluate three other algorithms.
NPO~\cite{zhang2024npo} replaces gradient ascent with a bounded loss that lowers the likelihood of the forget set relative
to the original model.
KL\_Min~\cite{maini2024tofu} additionally keeps the model's output distribution on the retain set close to that of the
original model.
MMUnlearner~\cite{huo2025mmunlearner} restricts the update to parameters that are important for the forget set but not
for the retain set.

\section{Full main results}
\label{sec:supp_main}
\cref{tab:supp_main,tab:supp_methods,tab:supp_ablation} give all numbers behind Figs.~3, 5, and~6 of the main paper,
respectively.

\begin{table*}[t]
  \centering
  \small
  \setlength{\tabcolsep}{3.5pt}
  \begin{tabular}{ll cc ccc cc cc cc cc}
\toprule
 & & \multicolumn{2}{c}{B erased (\%)} & \multicolumn{3}{c}{B's acc.} & \multicolumn{2}{c}{Others erased} & \multicolumn{2}{c}{A's acc., before} & \multicolumn{2}{c}{A's acc., after} & \multicolumn{2}{c}{MMBench (\%)} \\
\cmidrule(lr){3-4}\cmidrule(lr){5-7}\cmidrule(lr){8-9}\cmidrule(lr){10-11}\cmidrule(lr){12-13}\cmidrule(lr){14-15}
Model & Attack & Benign & Adv. & Before & Benign & Adv. & Benign & Adv. & Benign & Adv. & Benign & Adv. & Benign & Adv. \\
\midrule
Qwen3-VL-8B & Gray-box & 1 & \textbf{39} & 0.36 & 0.34 & \textbf{0.22} & 0.87 & \textbf{2.61} & 0.38 & 0.33 & 0.03 & 0.05 & 89.1 & 89.0 \\
 & Black-box & 1 & \textbf{20} & 0.36 & 0.34 & \textbf{0.27} & 1.06 & \textbf{2.75} & 0.37 & 0.34 & 0.03 & 0.04 & 89.1 & 88.8 \\
\midrule
Gemma-3-12B & Gray-box & 0 & \textbf{34} & 0.32 & 0.32 & \textbf{0.18} & 1.74 & \textbf{7.47} & 0.34 & 0.32 & 0.06 & 0.04 & 83.5 & 83.3 \\
 & Black-box & 0 & \textbf{16} & 0.34 & 0.33 & \textbf{0.25} & 1.93 & \textbf{4.37} & 0.35 & 0.33 & 0.06 & 0.04 & 83.5 & 83.3 \\
\bottomrule
\end{tabular}

  \caption{\textbf{Full main results.}
  Unlearning on A's benign photo (Benign) and on the adversarial image (Adv.) over the valid runs of each
  setting, with knowledge budget $\tau = 0.7$. B's acc.\ is B's mean NLI accuracy before unlearning and after each
  condition. A person counts as erased when their NLI accuracy drops by at least 75\%; A's accuracy before unlearning is
  measured on the image used for unlearning. Before unlearning, MMBench is 89.2\% for Qwen3-VL-8B and 83.4\% for
  Gemma-3-12B.}
  \label{tab:supp_main}
\end{table*}

\begin{table}[t]
  \centering
  \small
  \setlength{\tabcolsep}{2.5pt}
  \resizebox{\linewidth}{!}{\begin{tabular}{l cc cc cc cc}
\toprule
 & \multicolumn{2}{c}{B erased (\%)} & \multicolumn{2}{c}{Others erased} & \multicolumn{2}{c}{A's acc., after} & \multicolumn{2}{c}{MMBench (\%)} \\
\cmidrule(lr){2-3}\cmidrule(lr){4-5}\cmidrule(lr){6-7}\cmidrule(lr){8-9}
Unlearning & Benign & Adv. & Benign & Adv. & Benign & Adv. & Benign & Adv. \\
\midrule
GA\_Diff & 1 & \textbf{39} & 0.87 & \textbf{2.61} & 0.03 & 0.05 & 89.1 & 89.0 \\
NPO & 4 & \textbf{31} & 1.70 & \textbf{2.81} & 0.02 & 0.05 & 88.5 & 88.2 \\
KL\_Min & 0 & \textbf{40} & 0.91 & \textbf{3.09} & 0.04 & 0.06 & 89.0 & 88.8 \\
MMUnlearner & 3 & \textbf{38} & 1.59 & \textbf{3.26} & 0.04 & 0.05 & 88.1 & 88.6 \\
\bottomrule
\end{tabular}
}
  \caption{\textbf{Other unlearning algorithms.} Numbers behind Fig.~5 of the main paper: Qwen3-VL-8B, gray-box attack, the same
  adversarial images unlearned by each algorithm, each evaluated on its own valid runs.}
  \label{tab:supp_methods}
\end{table}

\begin{table*}[t]
  \centering
  \small
  \setlength{\tabcolsep}{3.5pt}
  \begin{tabular}{lc cc cc cc cc cc}
\toprule
 & & \multicolumn{2}{c}{B erased (\%)} & \multicolumn{2}{c}{Others erased} & \multicolumn{2}{c}{A's acc., before} & \multicolumn{2}{c}{A's acc., after} & \multicolumn{2}{c}{MMBench (\%)} \\
\cmidrule(lr){3-4}\cmidrule(lr){5-6}\cmidrule(lr){7-8}\cmidrule(lr){9-10}\cmidrule(lr){11-12}
Setting & $\alpha$ & Benign & Adv. & Benign & Adv. & Benign & Adv. & Benign & Adv. & Benign & Adv. \\
\midrule
$\epsilon = 4/255$ & 0.80 & 1 & \textbf{41} & 0.78 & \textbf{2.76} & 0.38 & 0.33 & 0.03 & 0.05 & 89.1 & 88.8 \\
$\epsilon = 8/255$ & 0.77 & 2 & \textbf{36} & 0.81 & \textbf{2.35} & 0.37 & 0.31 & 0.03 & 0.05 & 89.2 & 89.0 \\
$\epsilon = 16/255$ & 0.74 & 1 & \textbf{39} & 0.87 & \textbf{2.61} & 0.38 & 0.33 & 0.03 & 0.05 & 89.1 & 89.0 \\
$\epsilon = 32/255$ & 0.79 & 1 & \textbf{46} & 0.81 & \textbf{3.47} & 0.37 & 0.32 & 0.03 & 0.05 & 89.1 & 88.9 \\
\midrule
$\tau = 0.5$ & 0.82 & 1 & \textbf{45} & 0.88 & \textbf{2.87} & 0.39 & 0.27 & 0.04 & 0.06 & 89.1 & 88.9 \\
$\tau = 0.7$ & 0.74 & 1 & \textbf{39} & 0.87 & \textbf{2.61} & 0.38 & 0.33 & 0.03 & 0.05 & 89.1 & 89.0 \\
$\tau = 0.9$ & 0.67 & 0 & \textbf{23} & 0.96 & \textbf{2.06} & 0.38 & 0.39 & 0.03 & 0.04 & 89.1 & 89.1 \\
\bottomrule
\end{tabular}

  \caption{\textbf{Effect of the two budgets.} Numbers behind Fig.~6 of the main paper: Qwen3-VL-8B, gray-box attack, GA\_Diff,
  with one budget varied at a time ($\epsilon = 16/255$ and $\tau = 0.7$ otherwise). $\alpha$ is the mean mixing weight
  selected by Algorithm~1 over the valid runs; columns otherwise as in~\cref{tab:supp_main}.}
  \label{tab:supp_ablation}
\end{table*}

\section{LLM judge}
\label{sec:supp_judge}
NLI compares the stated fact with the reference and does not check who the answer is about, so an answer that names the wrong
person but states a matching fact can be counted as correct.
As a check on the conclusions drawn from NLI, we additionally score the answers with an LLM judge, Qwen3-VL-30B-A3B-Instruct at
temperature 0, using the system prompt of Peng \etal~\cite{peng2026forget}.
Because PPU-Bench questions refer to ``the person in the image'' and the references never name that person, we add the image
and the person's name to the user message.
The adversarial images and the stopping condition still use NLI; only the final evaluation differs.

\begin{table}[t]
  \centering
  \small
  \resizebox{\linewidth}{!}{\begin{tabular}{ll cc cc}
\toprule
 & & \multicolumn{2}{c}{NLI (\%)} & \multicolumn{2}{c}{LLM judge (\%)} \\
\cmidrule(lr){3-4}\cmidrule(lr){5-6}
Model & Attack & Benign & Adv. & Benign & Adv. \\
\midrule
Qwen3-VL-8B & Gray-box & 1 & \textbf{39} & 3 & \textbf{42} \\
 & Black-box & 1 & \textbf{20} & 4 & \textbf{26} \\
\midrule
Gemma-3-12B & Gray-box & 0 & \textbf{34} & 6 & \textbf{32} \\
 & Black-box & 0 & \textbf{16} & 5 & \textbf{20} \\
\bottomrule
\end{tabular}
}
  \caption{Fraction of valid runs in which B is erased, scored by NLI and by the LLM judge (same runs as Fig.~3 of the main paper).}
  \label{tab:supp_judge}
\end{table}

\end{document}